\documentclass[twocolumn,twocolappendix]{aastex7}

\usepackage{ulem}
\usepackage{amsmath}
\usepackage{graphicx}
\usepackage{natbib}
\usepackage{longtable}
\usepackage{supertabular,booktabs}
\usepackage{sidecap}
\usepackage{enumitem}
\usepackage{txfonts}
\usepackage{epstopdf}
\usepackage{tabularx}
\usepackage{ltablex}
\usepackage{multirow}
\usepackage{float}

\newcommand{\Msun}{M$_{\odot}$}

\newcommand{\erg}{\ensuremath{\mathrm{erg}}}

\newcommand{\B}[2]{\ensuremath{[\text{#1}/\text{#2}]}\xspace}
\begin{document}
\title{Are Nitrogen-Enhanced Metal-Poor (NEMP) Stars Evolved or Rotating CEMP Stars? Evidence from Detailed Chemical Analysis of Two New NEMP Stars}

\author[orcid=0009-0000-6607-9258,gname='Keerthy',sname= 'Manakkatt Vijayan']{ M. V. Keerthy}
\affiliation{Department of Physics, University of Calicut, Thenhipalam, Malappuram, Kerala-673635, India}
\affiliation{Department of Physics, Govt. Women's Polytechnic College, Kozhikode, Kerala - 673009, India}
\email{keerthymv@gmail.com}
\author[orcid=0000-0002-6517-7419,gname='Jeena',sname='Sankarankandath']{S. K. Jeena}
\affiliation{Indian Institute of Astrophysics, 
100 Feet Rd, Koramangala, Bengaluru, Karnataka 560034, India}
\email{jeenaunni44@gmail.com}
\author[orcid=0000-0002-3532-2793,gname=Drisya, sname='Karinkuzhi']{D. Karinkuzhi} 
\affiliation{Department of Physics, University of Calicut, Thenhipalam, Malappuram, Kerala-673635, India}
\affiliation{Institut d'Astronomie et d'Astrophysique, Universit\'e Libre de Bruxelles, ULB, Campus Plaine C.P. 226, Boulevard du Triomphe, 1050 Bruxelles, Belgium}
\email[show]{drdrisyak@uoc.ac.in}

 \author[orcid=0000-0002-6389-2697,gname=Projjwal, sname='Banerjee']{P. Banerjee} 
\affiliation{Department of Physics, Indian Institute of Technology, Palakkad}
\email[show]{projjwal@iitpkd.ac.in}
\author[orcid=0009-0009-8232-2997,gname='Han Joseph',sname= 'Anoop']{J A Han }
\affiliation{Indian Institute of Science Education and Research Pune, Pashan, Pune - 411008, India}
\email{hanjosephanoop@gmail.com}

\begin{abstract}
 
We present the chemical abundance analysis of two newly identified extremely metal-poor (EMP) red giant branch (RGB) stars, 2MASS J20031804$-$4317043 and 2MASS J01265856+0135153, based on high-resolution archival spectra obtained with the Ultraviolet and Visual Echelle Spectrograph on the Very Large Telescope. Non-local thermodynamic equilibrium analysis is employed wherever suitable model atoms are available. Both stars exhibit strong nitrogen enhancements (${\rm [N/Fe]}\gtrsim+1.56)$), nearly solar carbon (${\rm [C/Fe]}\lesssim+0.30$), and low barium abundances (${\rm [Ba/Fe]}\lesssim -0.58$), resembling nitrogen-enhanced counterparts of carbon-enhanced metal-poor stars without neutron-capture element enhancement (CEMP-no). Population III core-collapse supernova models with fallback broadly reproduce the abundance patterns up to the iron peak, although the supersolar [Ti/Fe] and [Mn/Fe] ratios remain unexplained. The heavy-element abundances are consistent with a solar r-process pattern. Dynamical analysis suggests a possible in-situ origin for 2MASS J20031804$-$4317043, whereas 2MASS J01265856+0135153 could be associated with the Helmi stream. 
We investigate the origin of the nitrogen enhancement through evolutionary carbon depletion. Standard mixing during the RGB can explain the nitrogen abundance of 2MASS J20031804$-$4317043 but not that of 2MASS J01265856+0135153, for which rotation-induced mixing provides a plausible explanation. These findings suggest that both stars may have originated as CEMP-no stars and that NEMP stars could represent evolved CEMP stars. Our results also highlight the importance of rotation-induced mixing in evolutionary carbon-abundance corrections and suggest that the current CEMP-no fraction among EMP stars may be underestimated, since rotational mixing has so far been neglected.

\end{abstract}

\keywords{\uat{Stellar evolution}{1599} ---\uat{Nucleosynthesis}{1131} --- \uat{Type II supernovae}{1731} --- \uat{Red supergiant stars}{1375}}

\section{Introduction}
\label{Sect:Intro}

Low-mass extremely metal-poor (EMP; ${\rm [Fe/H]}<-3.0$) stars of $\lesssim 0.9,M_\odot$ are among the oldest surviving stars in the Milky Way \citep{Beers&Christlieb2005}. These stars retain an almost pristine record of early Galactic chemical evolution. Formed from gas enriched by only a limited number of early events \citep{Bonifacio2015,Hansen2016,Yoon2020}, their surface abundances can be used to reconstruct the nucleosynthetic yields of the first generation (Pop III) stars and the physical conditions in the early Universe.

Within the EMP population, carbon-enhanced metal-poor (CEMP) stars, originally recognized as a distinct population by \citet{Beers1992}, are of particular importance. The initial classification required $[\mathrm{Fe/H}] < -1.0 \quad \text{and} \quad [\mathrm{C/Fe}] > +1.0$ \citep{Beers&Christlieb2005}, was later revised by \citep{Aoki2007} to $[\mathrm{C/Fe}] \geq +0.7$, for stars with $\log(L/L_\odot) \leq 2.3$. Among these, CEMP stars without heavy-element enhancement (${\rm [Ba/Fe]}<0$), referred to as CEMP-no stars, are thought to be fossil records of the early Universe since they are formed from gas polluted by first- and early-generation massive stars and not polluted by binary companions. Their significance is highlighted by their increasing frequency with decreasing metallicity, accounting for the majority of stars with ${\rm [Fe/H]}\lesssim-3.5$ \citep{Lee2013,Yong2013,Placco2014}. The high [C/Fe] in CEMP-no stars is thought to originate from nucleosynthesis in the earliest generations of massive stars. One class of models involves partial fallback of the innermost ejecta in faint supernovae, producing high ${\rm [C/Fe]}$ \citep{Umeda2003,heger2010nucleosynthesis,Tominaga2014}. Other models invoke rapidly rotating massive stars with CNO-enriched envelopes that are eventually ejected \citep{Meynet2006,Meynet2010,Chiappini2013}. While these models can explain ${\rm [C/Fe]}$, reproducing absolute carbon abundances is challenging. Recently, \citep{jeenaCEMP2023} have shown that carbon-rich winds and ejecta from rapidly rotating massive stars that undergo quasi-chemically homogeneous (QCH) evolution can provide a solution.

Another subclass of EMP stars that are closely associated with CEMP stars is nitrogen-enhanced metal-poor (NEMP) stars characterised by ${\rm [N/Fe]}>+0.5$ and ${\rm C/N}<-0.5$ \citep{Johnson-07}. A fraction of the CEMP stars, including CEMP-no stars, can have varying levels of nitrogen enhancement and can even be NEMP stars \cite{Masseron2010,Norris2013}. Such CEMP-no stars are difficult to explain and require a combination of fallback and mixing in rapidly rotating stars \citep{Maeder2015}.  A rarer class of NEMP stars has very high ${\rm [N/Fe]}>+1$ but normal or low ${\rm [C/Fe]}\lesssim +0.5$, along with low enhancement of heavy elements. Their origin is even harder to explain from massive stars. In this context, recent James Webb Space Telescope observations of bright, high-redshift galaxies indicate significant nitrogen enhancement \citep[e.g.,][]{bunker2023,castellano2024,mchaves2024,napolitano2025}. Thus, it is important to establish whether similar nitrogen enhancements existed in the early Milky Way and whether NEMP stars reflect the composition of the early Galactic gas or are evolved CEMP stars.

To explore this, we perform a comprehensive chemical abundance analysis of two such NEMP stars, 2MASS J01265856+0135153 and 2MASS J20031804$-$4317043, along with a detailed theoretical and dynamical assessment. Our analyses show that both stars are consistent with being CEMP-no stars that underwent carbon depletion via the CNO-I cycle during the red-giant branch (RGB) phase, but crucially, 2MASS J01265856+0135153 was aided by rotation. 

This paper is organized as follows. Section~\ref{Sect:Sample_selection} presents the target selection and observations, while Section~\ref{Sect:parameters} describes the derivation of atmospheric parameters. Section~\ref{Sect:abundances} discusses the elemental abundance analysis, including spectral line selection and fitting techniques. In Section~\ref{Sect:Nucleosynthesis}, we compare the observed abundance patterns with theoretical nucleosynthesis models. Section~\ref{sec:CN_intrinsic_process} examines the evolution of surface abundances due to internal mixing during RGB evolution. The kinematic and orbital properties of the stars are presented in Section~\ref{Sect:kinematics}, followed by the summary and conclusions in Section~\ref{Sect:conclusion}.
\section{Stellar target selection  and observations}
\label{Sect:Sample_selection}
We selected fifteen stars from the GALAH Survey Data Release 3 (DR3) \citep{Buder2021} with very low abundances of Ba, as reported in the GALAH database, as the selection criteria. The High-resolution spectra of these stars were subsequently retrieved from the ESO archive. Among the selected sample, we identified two stars, 2MASS J01265856+0135153 and 2MASS J20031804$-$4317043, that exhibit very high enrichment of nitrogen and the characteristic abundance patterns of CEMP-no stars, while the remaining stars show abundance signatures consistent with the limited-r process using the criteria given by \citet{Frebel2018} (Paper II, in preparation). In this paper, we present a detailed abundance analysis of these two newly identified stars. Archival spectra of these stars were available in two wavelength regions, 328.2$-$456.3 nm (R $\approx$ 40{,}970), signal-to-noise ratio (S/N $\sim$ 40) and 472.6$-$683.5 nm (R $\approx$ 42{,}310), (S/N $\sim$ 150), enabling reliable abundance determinations of light elements and neutron-capture elements. 
 \section{Derivation of atmospheric parameters}
\label{Sect:parameters}

 \begin{table*}
\centering
\caption{The Atmospheric Parameters of the Program Stars ( Here $\xi$ is the Microturbulence Velocity).}

\label{Tab:program_stars}
\begin{tabular}{%
l@{\hspace{9pt}}%
c@{\hspace{9pt}}%
c@{\hspace{9pt}}%
c@{\hspace{9pt}}%
c@{\hspace{16pt}}
c@{\hspace{9pt}}%
c@{\hspace{9pt}}%
c@{\hspace{9pt}}%
c@{\hspace{16pt}}
c}
  
\hline
\\
Star name & \multicolumn{4}{c}{\textbf{LTE}} &  & \multicolumn{3}{c}{\textbf{NLTE}} \\
\cline{2-5}\cline{7-9}\\

     & $T_{\rm eff}$ & $\log g$ & $\xi$ & [Fe/H] & & $T_{\rm eff}$ & $\log g$ &   [Fe/H] \\
       & (K) & (cms$^{-2}$) & (kms$^{-1}$) &  & & (K) & (cms$^{-2}$) &   \\
\hline 
\\
2MASS J01265856+0135153 & 4113 $\pm$ 56 & 0.70 $\pm$ 0.20& 1.83 $\pm$ 0.07 & $-$3.84  $\pm$ 0.13 & {} & 4450 $\pm$ 50 &1.00  $\pm$ 0.20 & $-$3.41  $\pm$ 0.11 \\
2MASS J20031804$-$4317043 & 4150 $\pm$ 62 & 0.50 $\pm$ 0.21 & 2.10 $\pm$ 0.09& $-$3.70 $\pm$ 0.12 & {} & 4460 $\pm$ 40 & 0.90 $\pm$ 0.15 &  $-$3.21 $\pm$ 0.09 \\

\hline
\end{tabular}
\medskip\\
\end{table*}
The stellar atmospheric parameters were estimated under non-local thermodynamic equilibrium (NLTE) assumptions. The NLTE calculations were carried out for the derivation of individual elemental abundances whenever model atoms and departure coefficient grids were available.
 
The LTE atmospheric parameters were initially estimated using the semi-automated spectral analysis code \texttt{BACCHUS} \citep{Masseron2016}, following the procedures described in \citet{Karinkuzhi2018,Karinkuzhi2021}. These parameters, listed in Table~\ref{Tab:program_stars}, were adopted as initial estimates for further refinement under NLTE conditions. The Fe {\sc i} and Fe {\sc ii} abundances were subsequently determined under NLTE assumptions using the one-dimensional NLTE radiative transfer code \texttt{TURBOSPECTRUM} (1D NLTE TS v20.0) \citep{Alvarez1998,Plez2012,Turbospectrum2020,Gerber2023}), together with the publicly available model atoms and departure-coefficient grids from \citet{Modelatom}.  Solar abundances were adopted from \citet{Asplund2009}. We primarily used the Gaia-ESO line list \citep{Heiter2021}, with atomic data for C, N, O, Mg, and Si updated using \citet{Magg2022}. We also included a few additional line lists from the VALD database \citep{Ryabchikova2015} to complement the Gaia-ESO line list.

\begin{figure*}
\centering
\includegraphics[width=\textwidth]{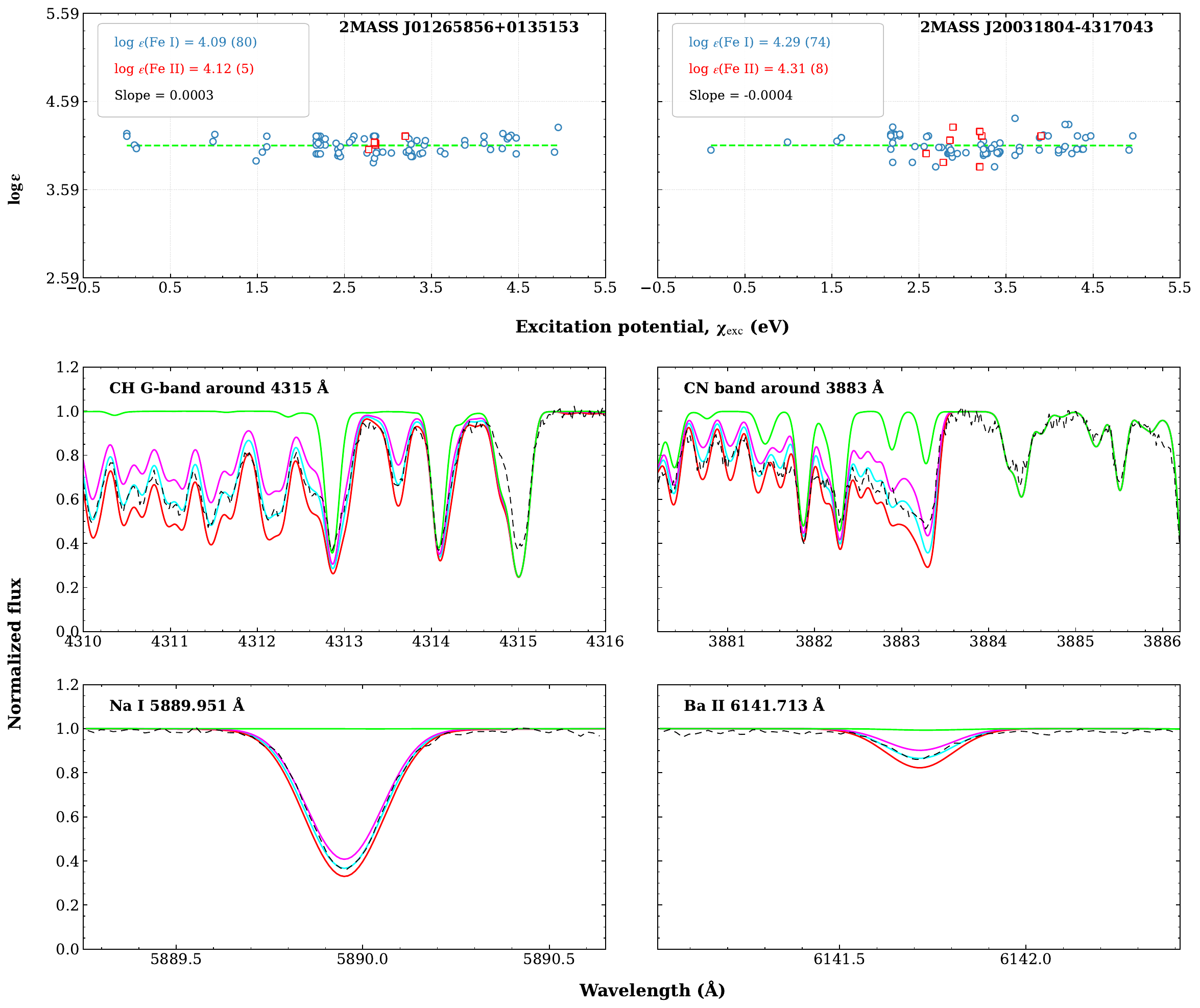}
\caption{The absolute Fe abundances from  Fe {\sc i} (blue open circles)  and  Fe {\sc ii} (red open squares) lines, as a function of excitation potential, $\chi_{\mathrm{exc}}$, for 2MASS J01265856+0135153  and 2MASS J20031804$-$4317043, are presented in the top panel. 
    The mean abundances, number of lines of each species, and the abundance slope are shown in each panel.  In the middle panel, the spectral syntheses of the CH G-band region around 4315 \AA~ and the CN band region at about 3883 \AA~ are presented for 2MASS J20031804-4317043.  The bottom panel displays spectral syntheses of the Na I 5889.951 \AA~ and Ba II 6141.713 \AA~ lines for 2MASS J01265856+0135153. The observed spectrum is represented as black dashed lines, and synthetic spectra are plotted for four distinct abundances: adopted abundance (cyan solid line), $\pm$0.2 dex from adopted abundance (red and magenta solid lines), and null abundance (green solid line).}
\label{fig:abundances}

\end{figure*}

The NLTE atmospheric parameters were derived following the methodology described by \citet{Riyas2026b}. We refined $T_{\mathrm{eff}}$ and $\log g$ by enforcing excitation and ionization equilibrium, respectively, using only weak Fe {\sc i} and Fe {\sc ii} lines, as shown in the upper panel of  Figure ~\ref{fig:abundances}. The final metallicity was derived from the NLTE Fe abundances. The microturbulent velocities (\(\xi\)) are not expected to differ significantly from their LTE-derived values under NLTE conditions over the parameter range covered by our sample \citep{Lind2012}; therefore, we retained the LTE-derived values for our analysis.  The effect of this choice was further verified by varying \(\xi\) by \(\pm 0.5\ \mathrm{km\,s^{-1}}\), which produced no significant changes in the estimated abundances.

\section{Discussion on elemental abundances}
\label{Sect:abundances}
\begin{figure*}
    \centering
    \includegraphics[width=1.0\linewidth]{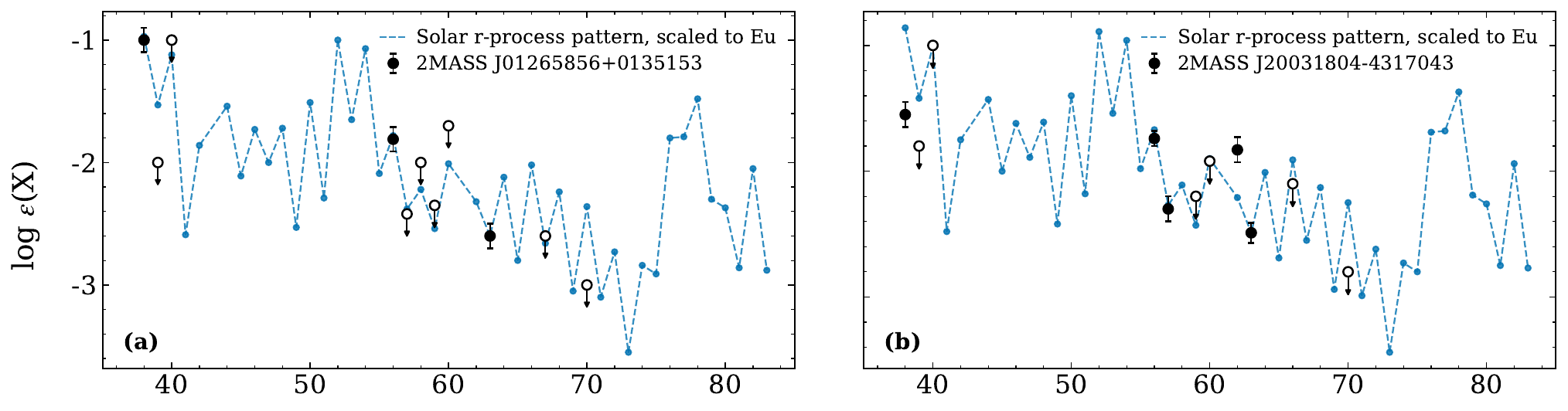}
    \includegraphics[width=1.0\linewidth]{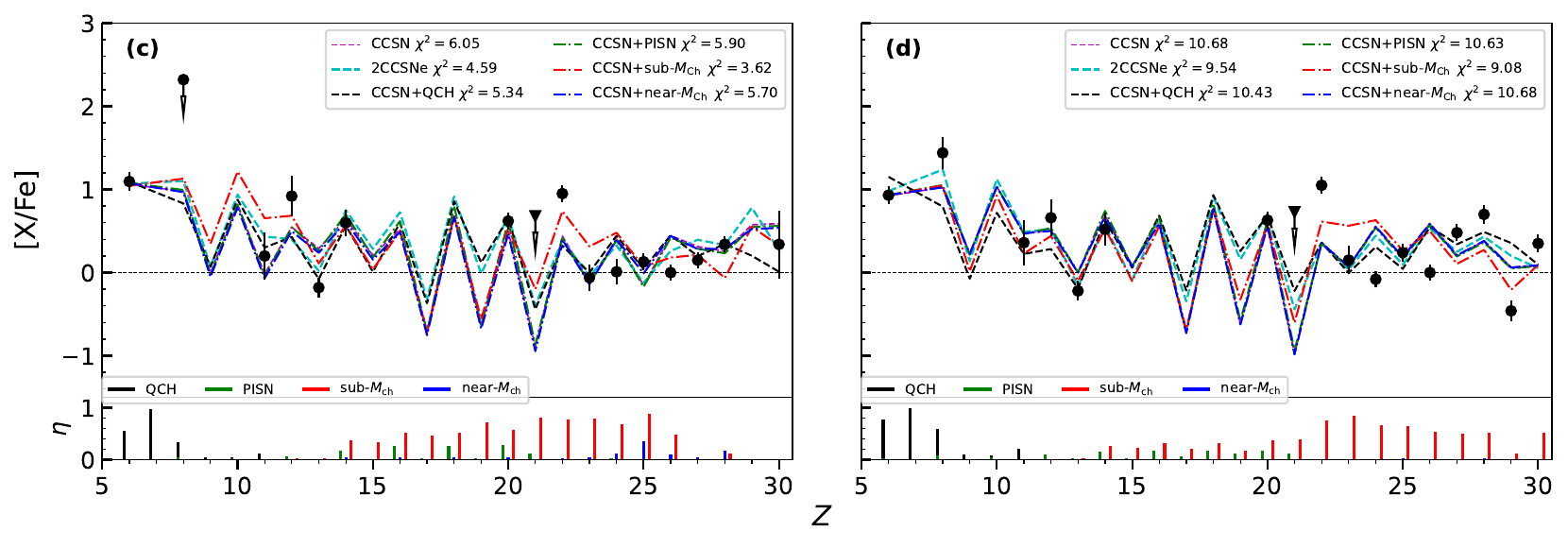}\\
    
    \caption{Top: {The observed heavy element abundances of 2MASS J01265856+0135153 (a) and 2MASS J20031804-4317043 (b) are compared with solar system r-process abundances from \citet{Goriely1999} after scaling with Eu abundance. The blue dashed line exhibits the scaled solar system r-process pattern. Solid black circles represent the observed abundances. The uncertain abundances are marked as open black circles with downward arrows and are treated as upper limits.}  Bottom: The observed elemental abundance pattern up to iron peak of 2MASS J01265856+0135153 (c) and 2MASS J20031804-4317043 (d) compared with the best-fit models from various scenarios: CCSN, 2CCSNe, CCSN+QCH, CCSN+near-${\rm M_{Ch}}$, CCSN+sub-${\rm M_{Ch}}$, and CCSN+PISN. The narrow panels below show the fraction $\eta$ for all elements produced by QCH wind, near-${\rm M_{Ch}}$, sub-${\rm M_{Ch}}$, and PISN in CCSN+QCH, CCSN+near-${\rm M_{Ch}}$, CCSN+sub-${\rm M_{Ch}}$, CCSN+PISN, respectively. }
    \label{fig:best_fits}
\end{figure*}

The elemental abundances were determined using the spectrum-synthesis method.  The NLTE model atoms for different elements were adopted from the studies presented in the footnotes of Table~\ref{tab:abundances} and the corresponding abundances were determined using NLTE calculations. The abundances of the remaining elements were determined under the LTE approximation. The atomic lines used to determine the individual elemental abundances were taken from the line lists of \citet{Riyas2026a} and \citet{Riyas2026b}. 
The derived abundances of C, N, O, the $\alpha$ elements, iron-peak elements, and neutron-capture elements, along with the number of atomic or molecular lines used to derive these abundances, are presented in Table~\ref{tab:abundances}.
Representative spectrum syntheses of the molecular CH and CN bands and the atomic features of Na {\sc i} and Ba {\sc ii} are depicted in the middle and lower panels of  Fig.~\ref{fig:abundances}. Owing to severe line blending and/or low S/N at the blue end of the spectra, the abundances of some neutron-capture elements could be derived using only one or two atomic lines and are therefore flagged as uncertain or reported as upper limits in  Table~\ref{tab:abundances}. The heavy element abundances, though uncertain, are then compared to the solar system r-process pattern in Fig.~\ref{fig:best_fits}a--b and appear to be consistent with the solar system r-process pattern. The total uncertainties in elemental abundances are estimated as explained in Appendix~\ref{app:Uncertainties} and the computed values are presented in Table~\ref{tab:abundances}. The details of the abundance measurements are presented for the key elements C, N, and O in Appendix~\ref{app:Elemental Abundances}.

\begin{table*}[h!]
\caption{Elemental Abundances \label{tab:abundances}}
\begin{tabular}{l@{\hspace{9pt}}c@{\hspace{9pt}}l@{\hspace{9pt}}r@{\hspace{9pt}}r@{\hspace{9pt}}r@{\hspace{9pt}}r@{\hspace{9pt}}r@{\hspace{9pt}}r@{\hspace{9pt}}r@{\hspace{9pt}}r@{\hspace{9pt}}r@{\hspace{9pt}}r@{\hspace{9pt}}r}

\hline
\\
\multicolumn{3}{c}{} &
\multicolumn{3}{c}{2MASS J01265856+0135153} &
\multicolumn{1}{c}{} &
\multicolumn{3}{c}{2MASS J20031804$-$4317043} \\
\cline{4-6}\cline{8-10}
\\
Element & Z & log$_{\odot}{\epsilon}\tablenotemark{a}$ & log${\epsilon}$&$\sigma_{l}$ (N)& [X/Fe] $\pm~\sigma_{t}$ & & log${\epsilon}$&$\sigma_{l}$ (N)& [X/Fe] $\pm~\sigma_{t}$  \\

\hline
\\
C  & 6  & 8.43 &   4.90  &   0.10(1)  & $-$0.12  $\pm$ 0.11 &  & 5.52 &   0.10(1)  & +0.30   $\pm$ 0.11 & &  \\

N  & 7  & 7.83 &  6.20  &   0.10(1)  & +1.78  $\pm$ 0.29 &  & 6.18  &   0.03(2)  & +1.56  $\pm$ 0.27 & &  \\
O\tablenotemark{b}$_{\rm NLTE}$  & 8  & 8.69 & 7.62\tablenotemark{c}  &   0.10(1)  & +2.34   $\pm$ 0.21 &  & 6.95  &   0.05(2)  & +1.47   $\pm$ 0.19 & &   \\
Na\tablenotemark{b}$_{\rm NLTE}$ & 11 & 6.24 & 3.31  &   0.10(2)  & +0.48   $\pm$ 0.28 &  & 3.53  &   0.09(4)  & +0.50   $\pm$ 0.27 & &  \\
Mg\tablenotemark{b}$_{\rm NLTE}$  & 12 & 7.60 & 5.09 &   0.14(2)  & +0.90   $\pm$ 0.24 &  & 5.04  &   0.04(2)  & +0.65   $\pm$ 0.22 & &  \\
Al\tablenotemark{b}$_{\rm NLTE}$  & 13 & 6.45 & 3.15 &   0.10(1)  & +0.11   $\pm$ 0.12 &  & 3.20  &   0.10(1)  & $-$0.04   $\pm$ 0.12 & &  \\
Si\tablenotemark{b}$_{\rm NLTE  }$  & 14 & 7.51 & 4.80 &   0.10(1)  & +0.70   $\pm$ 0.16 &  & 5.03  &   0.23(2)  & +0.73   $\pm$ 0.20 & &  \\
Ca\tablenotemark{b}$_{\rm NLTE}$ & 20 & 6.34 &  3.57  &   0.07(5)  &+0.64   $\pm$ 0.09 &  & 3.79  &   0.12(10)  & +0.66   $\pm$ 0.10 & &  \\
Sc & 21 & 3.15 & 0.37 &   0.07(5)  & +0.63  $\pm$ 0.07 &  & 0.63 &   0.03(6)  & +0.69  $\pm$ 0.07 & &  \\
Ti\tablenotemark{b}$_{\rm NLTE}$ & 22 & 4.95 & 2.49  &   0.10(8)  & +0.95   $\pm$ 0.08 &  & 2.80  &   0.09(8)  & +1.06   $\pm$ 0.08 & &  \\
V  & 23 & 3.93 & 0.58 &   0.10(1)  & +0.06   $\pm$ 0.16 &  & 1.00  &   0.20(3)  & +0.28   $\pm$ 0.17 & &  \\
Cr\tablenotemark{b}$_{\rm NLTE}$ & 24 & 5.64 &  2.29  &   0.15(5)  & +0.06 $\pm$ 0.10 &  & 2.41  &   0.07(5)  & $-$0.02 $\pm$ 0.09 &  & \\
Mn\tablenotemark{b}$_{\rm NLTE}$ & 25 & 5.43 & 2.16 &   0.04(3)  & +0.14   $\pm$ 0.07 &  & 2.48  &   0.17(4)  & +0.26  $\pm$ 0.11 & &  \\
Fe\tablenotemark{b}$_{\rm NLTE}$ & 26 & 7.50 & 4.09  & 0.09(85)    &   $-$ &  & 4.29 & 0.11  (82)  &    $-$  & &  \\
Co & 27 & 4.99 &  1.71 &   0.10(2)  & +0.13  $\pm$ 0.08 &  & 2.25  &   0.05(2)  & +0.47  $\pm$ 0.06 & &  \\
Ni\tablenotemark{b}$_{\rm NLTE}$ & 28 & 6.22 & 3.21  &   0.07(5)  & +0.40   $\pm$ 0.08 &  & 3.78  &   0.20(6)  & +0.77  $\pm$ 0.11 & &  \\
Cu & 29 & 4.19 & $-$  &   $-$  &    $-$ &  & 0.60 &   0.10(1)  & $-$0.38   $\pm$ 0.13 & & \\
Zn & 30 & 4.56 & 1.58  &   0.10(1)  & +0.43   $\pm$ 0.11 &  & 1.80  &   0.10(1)  & +0.45   $\pm$ 0.11 & &  \\
Sr\tablenotemark{b}$_{\rm NLTE}$ & 38 & 2.87 &$-$1.00 &   0.10(2)  & $-$0.46  $\pm$ 0.18 &  & $-$1.55  &   0.10(2)  &$-$1.21   $\pm$ 0.18 & &  \\
Y\tablenotemark{b}$_{\rm NLTE}$  & 39 & 2.21 & $-$2.00\tablenotemark{c}  &   0.10(1)  & $-$0.80   $\pm$ 0.11 &  & $-$1.80\tablenotemark{c}  &   0.10(2)  & $-$0.80  $\pm$ 0.09 &  &  \\
Zr & 40 & 2.58 &  $-$1.00\tablenotemark{c}  &   0.10(1)  & $-$0.17   $\pm$ 0.11 &  & $-$1.00\tablenotemark{c} &   0.10(1)  & $-$0.37   $\pm$ 0.11 & &  \\
Ba\tablenotemark{b}$_{\rm NLTE}$ & 56 & 2.18 & $-$1.81  &   0.10(4)  & $-$0.58   $\pm$ 0.06 &  & $-$1.74  &   0.06(4)  & $-$0.71   $\pm$ 0.05 & &  \\
La & 57 & 1.10 & $-$2.42\tablenotemark{c}  &   0.03(2)  & $-$0.11   $\pm$ 0.07 &  & $-$2.30 &   0.10(2)  & $-$0.19   $\pm$ 0.10 & &  \\
Ce & 58 & 1.58 & $-$2.00\tablenotemark{c}   &   0.10(1)  &$-$0.17   $\pm$ 0.12 &  & $-$  &   $-$  & $-$ & &  \\
Pr & 59 & 0.72 & $-$2.35\tablenotemark{c}   &   0.10(1)  & +0.34   $\pm$ 0.11 &  & $-$2.20\tablenotemark{c}   &   0.10(2)  & +0.29   $\pm$ 0.08  &  & \\
Nd & 60 & 1.42 & $-$1.70\tablenotemark{c}   &   0.10(2)  & +0.29   $\pm$ 0.09 &  & $-$1.92\tablenotemark{c}   &   0.15(2)  & $-$0.13 $\pm$ 0.12 & &  \\
Sm & 62 & 0.96 & $-$  &  $-$   & $-$  &  & $-$1.83  &   0.10(2)  & +0.42   $\pm$ 0.10 & &  \\
Eu\tablenotemark{b}$_{\rm NLTE}$ & 63 & 0.52 & $-$2.60 &   0.10(2)  & +0.29  $\pm$ 0.07 &  & $-$2.49  &   0.08(3)  & +0.20   $\pm$ 0.05 & &  \\
Dy & 66 & 1.10 & $-$ &   $-$  & $-$   &  & $-$2.10\tablenotemark{c}   &   0.20(2)  & +0.01   $\pm$ 0.14 & &  \\
Ho & 67 & 0.48 & $-$2.60\tablenotemark{c}   &   0.10(1)  & +0.33  $\pm$ 0.11 &  & $-$  &   $-$  & $-$ & & \\
Yb & 70 & 0.84 & $-$3.00\tablenotemark{c}  &   0.10(1)  & $-$0.43   $\pm$ 0.15 &  & $-$2.80\tablenotemark{c}  &   0.10(1)  & $-$0.43  $\pm$ 0.15 & &  \\
\hline
\\

\end{tabular}

\tablenotetext{a} {\citet{Asplund2009}} 
\tablenotetext{b} {NLTE model atoms are adopted from the following studies: H \citep{Mashonkina2008}, O \citep{Bergemann2021}
, Na \citep{Larsen2022}, Mg \citep{Bergemann2017}, Si \citep{Bergemann2013,Magg2022}, Ca \citep{Mashonkina2017,Semenova2020}, Ti \citep{Bergemann2011},
Mn \citep{Bergemann2019} , Fe \citep{Bergemann2012b,Semenova2020}, Co \citep{Bergemann2010,Yakovleva2020}, Ni \citep{Bergemann2021, Voronov2022}, Sr \citep{Bergemann2012a},Y \citep{Storm2023}, Ba \citep{Gallagher2020}, and Eu \citep{Storm2024}}
\tablenotemark{c} Upper limit due to noisy/blended region\\

\end{table*}
 
\section{Theoretical Abundance Analyses up to Iron Peak}
\label{Sect:Nucleosynthesis}
We follow the procedure described in \citet{jeena2024ApJ} for comparing the observed abundance patterns of 2MASS J01265856+0135153 and 2MASS J20031804$-$4317043 with theoretical nucleosynthetic yields. We consider ejecta from core-collapse supernovae (CCSNe) and their combination with sub-Chandrasekhar (${\rm M_{Ch}}$) SN Ia, near-Chandrasekhar mass SN Ia, pair-instability supernovae (PISNe), and wind ejecta from rapidly-rotating QCH stars. 

The details of the different theoretical scenarios are discussed in appendix~\ref{app:theoretical scenarios}. In our analysis, we adopt the observed [(C+N)/Fe] as [C/Fe] to account for evolutionary changes and reduce [Na/Fe] by $0.3$ and $0.2$ dex for 2MASS J01265856+0135153 and 2MASS J20031804$-$4317043, respectively, to account for sodium enhancement during the RGB phase (see Section~\ref{sec:CN_intrinsic_process} and \ref{sec:Na}).

\subsection{2MASS J01265856+0135153}

The observed abundances of 2MASS J01265856+0135153 and the predicted abundance patterns from the best-fit models are compared in Figure~\ref{fig:best_fits}c, with the corresponding model parameters listed in Table~\ref{tab:best_fit_parms}. Among the enrichment scenarios considered, CCSN+sub-${\rm M_{Ch}}$ provides the best fit ($\chi^2=3.62$), combining ejecta from the M08\_05 sub-${\rm M_{Ch}}$ SN Ia model and the \texttt{z17}-$S_4$ CCSN model with substantial fallback ($1.04\,{\rm M}_\odot$). The sub-${\rm M_{Ch}}$ SN Ia contributes significantly to most elements from Si\hbox{--}Fe, yielding a reasonably good overall agreement with the observed abundances. However, the supersolar abundance ratios ${\rm [Mn/Fe]}\sim0.14$ and ${\rm [Mn/Cr]}\sim0.06$ cannot be simultaneously reproduced by any of the CCSN, SN Ia, or PISN models considered.

The 2CCSNe scenario also provides a reasonably good fit ($\chi^2=4.59$), combining ejecta from the \texttt{z10.6}-$S_4$ and \texttt{z18.8}-$S_4$ models. In contrast, the best-fit single CCSN model, \texttt{z15.2}-$S_4$, yields a poorer fit ($\chi^2=6.05$). The CCSN+QCH scenario, combining the \texttt{z11.2}-$S_4$ CCSN and \texttt{z30} QCH models, gives $\chi^2=5.34$. Although the QCH contribution modifies the predicted C\hbox{--}O abundances, it offers only a modest improvement over the single CCSN model. Similarly, the CCSN+PISN and CCSN+near-${\rm M_{Ch}}$ scenarios yield $\chi^2=5.90$ and $5.70$, respectively, comparable to the single CCSN fit.  This indicates that PISN and near-${\rm M_{Ch}}$ contributions are negligible in this star.

\subsection{2MASS J20031804$-$4317043}
Figure~\ref{fig:best_fits}d compares the observed abundances of 2MASS J20031804$-$4317043 with the predictions of the best-fit enrichment models, whose parameters are summarized in Table~\ref{tab:best_fit_parms}. Like 2MASS J01265856+0135153, this star shows supersolar abundance ratios of ${\rm [Mn/Fe]}\sim0.26$ and ${\rm [Mn/Cr]}\sim0.28$, which challenge all the nucleosynthetic models explored here. Although no model simultaneously reproduces the observed Cr and Mn abundances, the CCSN+sub-${\rm M_{Ch}}$ scenario yields the lowest $\chi^2$ of 9.08. This solution combines the M09\_10 sub-${\rm M_{Ch}}$ SN Ia ejecta with those of the \texttt{z20}-$S_4$ CCSN model, involving a substantial fallback of $2.32\,{\rm M}_\odot$. While the resulting abundance pattern agrees reasonably well with observations up to Ca, appreciable deviations persist for several Fe-peak elements, notably Ti, Cr, Co, Ni, and Zn.

A slightly higher $\chi^2$ of 9.54 is obtained when we consider enrichment from 2CCSNe, combining yields from the \texttt{z11}-$S_4$ and \texttt{z35}-$S_4$ models. By comparison, the single CCSN scenario favors the \texttt{z16.8}-$S_4$ model with a fallback of $1.07\,{\rm M}_\odot$, yielding $\chi^2=10.68$. CCSN+QCH enrichment results in modest improvement ($\chi^2=10.43$), as its influence is largely confined to C, N, and O rather than the Fe-peak elements responsible for the major discrepancies. Similarly, the best-fit models from CCSN+PISN and CCSN+near-${\rm M_{Ch}}$ scenarios give $\chi^2=10.63$ and 10.68, respectively. This indicates that there is no discernible signature of either PISN or near-${\rm M_{Ch}}$ SN Ia. Thus, although the CCSN+sub-${\rm M_{Ch}}$ scenario is marginally favored, the relatively small differences in fit quality and the persistent Fe-peak abundance discrepancies limit the ability to distinguish among the enrichment pathways.

\section{Nitrogen enhancement from evolutionary carbon depletion}\label{sec:CN_intrinsic_process}
\label{Sect:mixing_CNO}

The low $\log g$ values, strong nitrogen enhancement, and highly subsolar ${\rm [C/N]}<-1$ in both stars suggest that internal mixing during the RGB phase could have converted the initial surface carbon into nitrogen through the CNO-I cycle. To explore this possibility, we use the stellar evolution code MESA version 15140 \citep{MESA1,MESA2,MESA3,MESA4,MESA5}. We evolve a $0.8\,M_\odot$ star from the pre-main sequence (MS) through the RGB tip to the AGB phase, where it again approaches the tip following central He depletion. The MESA model parameters are described in Appendix~\ref{sec:mesa}.

We consider models with ${\rm [Fe/H]}=-3.3$, consistent with the measured metallicities of both stars. Incidentally, both stars also have nearly identical values of $\log \epsilon({\rm N})=+6.2$, which we adopt as the initial carbon enrichment. This corresponds to ${\rm [C/Fe]_{ini}}=+1.1$ for a progenitor with ${\rm [Fe/H]}=-3.3$. However, given the relatively large uncertainty of $\sim 0.3$ dex in the observed $\log \epsilon({\rm N})$, we also consider models with ${\rm [C/Fe]_{ini}}=+0.9$ to examine whether they provide a better fit to the observations. For simplicity, we adopt solar-scaled abundance ratios for the CNO isotopes, i.e., ${\rm [C/N]_{ini}=[C/O]_{ini}}=0$. This also implies that our models are nitrogen-enhanced, i.e., ${\rm [N/Fe]_{ini}}=+1.1$ and +0.9, but since solar $\log ({\rm C/N})_\odot=0.6$ and $\log ({\rm O/N})_\odot=0.76$, the initial CNO enrichment is dominated by carbon and oxygen.

\begin{figure*}
    \centering
    \includegraphics[width=\columnwidth]{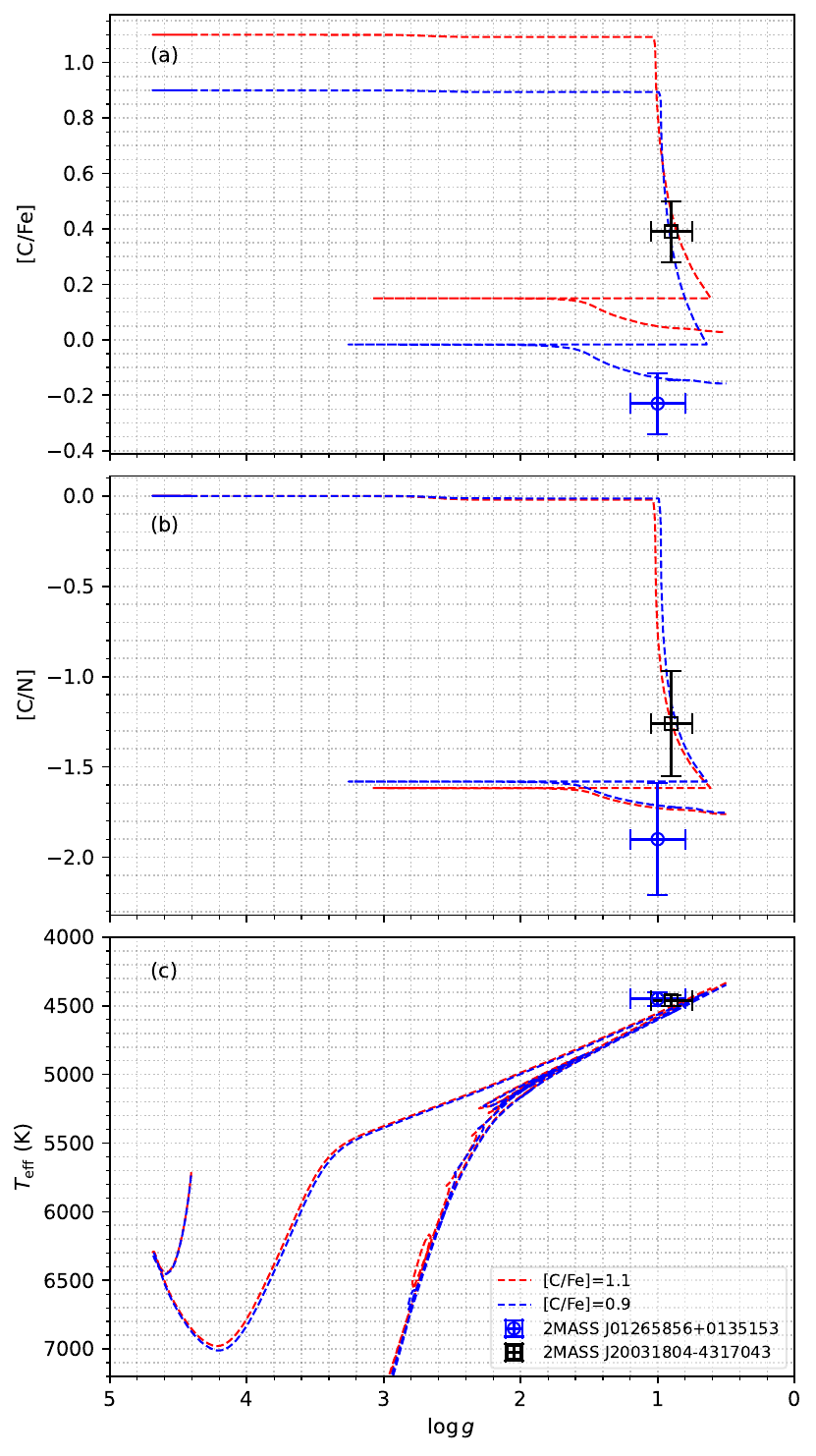}
    \includegraphics[width=\columnwidth]{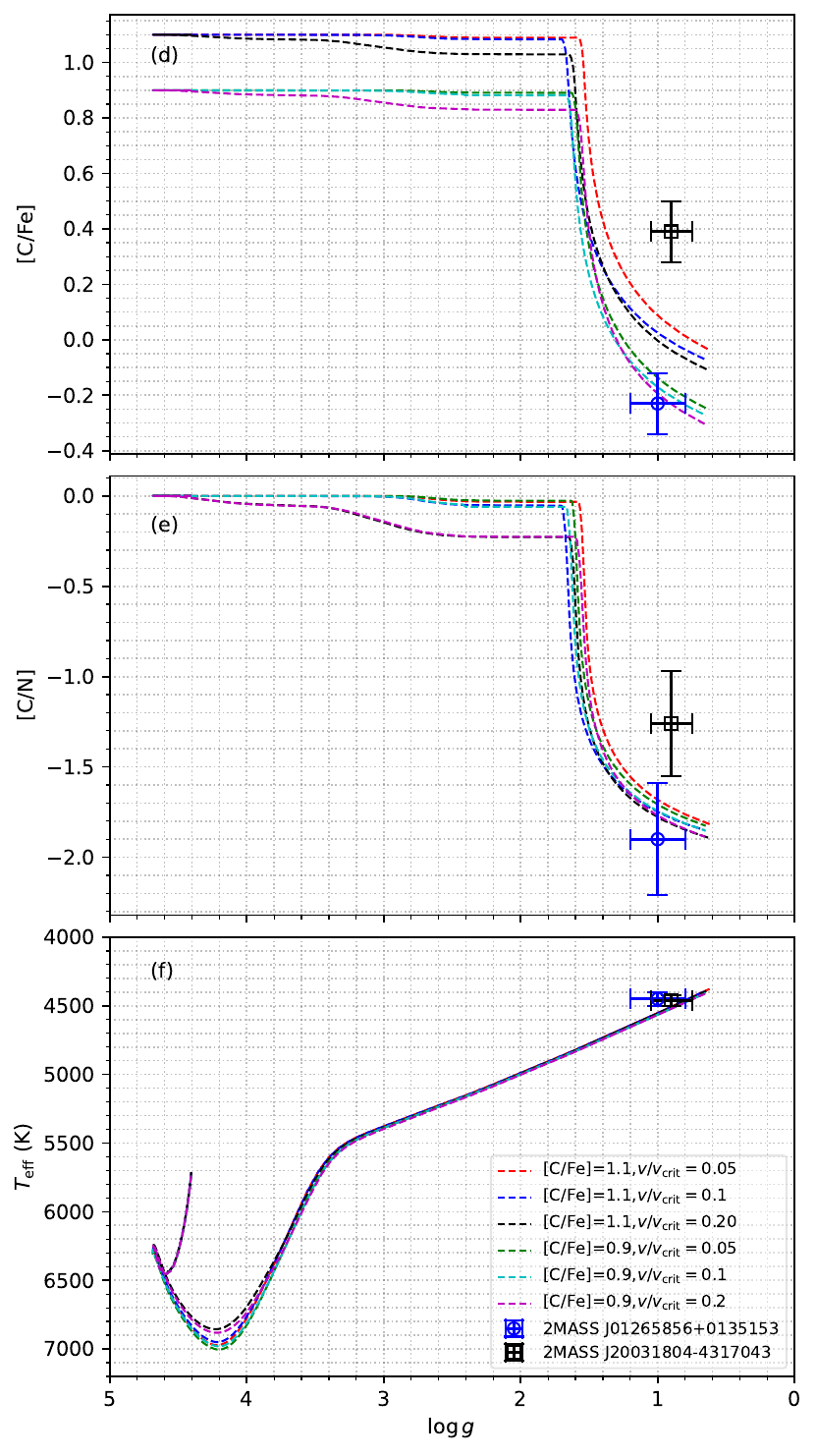}
    \caption{(a) Evolution of surface [C/Fe] with $\log g$ for two $0.8\,M_\odot$ models with ${\rm [Fe/H]}=-3.3$ but with ${\rm [C/Fe]_{ini}}=+1.1$ and ${\rm [C/Fe]_{ini}}=+0.9$. (b) Same as (a) but the evolution of surface [C/N] with $\log g$.  (c) Corresponding evolution of $T_{\rm eff}$ with $\log g$. The observed values of [C/Fe], [C/N], $T_{\rm eff}$, and $\log g$ along with $1\sigma$ uncertainty, are plotted for 2MASS J01265856+0135153 (black circle) and 2MASS J20031804-4317043 (black square). Note that we adjusted [C/Fe] by -0.11 dex and +0.09 dex for 2MASS J01265856+0135153 and 2MASS J20031804-4317043, respectively, to account for the difference in [Fe/H] between the model and the measured value for these stars. 
    (d)--(f) Same as (a)--(c) but for rotating models with $v_{\rm rot}$ of $5\%$, $10\%$, and $20\%$ of the critical speed $v_{\rm crit}$. The evolution is only shown up to the RGB tip.}
    \label{fig:CN_norot}
\end{figure*}

Figure~\ref{fig:CN_norot}a--b show the evolution of [C/Fe] and [C/N] with $\log g$ from MS to the RGB tip and subsequently through core helium burning to the AGB phase. The observed [C/Fe] and [C/N], along with their $1\sigma$ uncertainties, are also plotted for both stars. As seen in the figure, the evolution of [C/Fe] with $\log g$ is similar for models with initial ${\rm [C/Fe]_{ini}}=+1.1$ and $+0.9$, differing mainly by a vertical shift of $\sim 0.2$ dex. The surface carbon abundance begins to decrease at $\log g\sim 1$, reaching the RGB tip at $\log g\sim 0.6$ with a total decrease of $\sim 0.9$ dex. Thereafter, [C/Fe] remains constant throughout core He burning, while $\log g$ increases due to contraction. Following central helium depletion, as the star again approaches the tip in the AGB phase, [C/Fe] begins to decrease at $\log g\sim 1.6$, with a further reduction of $\sim 0.15$ dex by the tip. The evolution of surface [C/N] is qualitatively similar to [C/Fe] and nearly identical for both models. It decreases by $\sim 1.6$ dex up to the RGB tip, followed by a further decrease of $\sim 0.15$ dex as the star approaches the tip in the AGB phase.

Restricting the evolution to the RGB tip, the observed [C/Fe] and [C/N] of 2MASS J20031804-4317043 agree well with both models within the $1\sigma$ uncertainty. The observed $T_{\rm eff}$ and $\log g$ are also consistent with the model calculations (see Figure~\ref{fig:CN_norot}c). In contrast, neither [C/Fe] nor [C/N] of 2MASS J01265856+0135153 can be reproduced by the models up to the RGB tip. However, allowing evolution beyond the RGB tip, both can be matched by the model with ${\rm [C/Fe]_{ini}}=+0.9$ in the AGB phase. We note that the observed $T_{\rm eff}$ and $\log g$ are consistent with either the RGB or AGB phase within the uncertainties, as these values are nearly indistinguishable between the two phases. We note here that because we take ${\rm [C/N]_{ini}}=0$, implies ${\rm [N/Fe]_{ini}=[C/Fe]}$, i.e., initial nitrogen is also enhanced. However, the results are almost unchanged for models with ${\rm [N/Fe]_{ini}}=0$, since initial carbon abundance dominates over nitrogen in both cases (see Section~\ref{sec:Nsolar}). 

As an aside, we note that the surface sodium abundance also increases during the RGB phase at $\log g\lesssim 1$, coinciding exactly with the onset of the surface [C/Fe] and [C/N] depletion where $^{20}{\rm Ne}$ is converted to  $^{23}{\rm Na}$ via the Ne-Na cycle. In our models, independent of ${\rm [C/Fe]_{ini}}$, [Na/Fe] increases by $\sim 0.22$ dex at $\log g=0.9$ and by $\sim 0.3$ dex at the RGB  (see Figure~\ref{fig:Na} in Appendix~\ref{sec:Na}). This suggests that the initial [Na/Fe] of 2MASS J20031804$-$4317043 was $\sim 0.2$ dex lower than the measured value.

\subsection{2MASS J01265856+0135153 as a Rotating Star}

Although 2MASS J01265856+0135153 could be in the AGB phase, finding stars in this phase is statistically less likely than in the RGB phase due to its much shorter duration. However, if 2MASS J01265856+0135153 is in the RGB phase, additional mixing is required to explain the C depletion, assuming it is a CEMP-no star. We consider rotation as a possible source of this additional mixing. We evolve the same models as before, now including rotation, with initial rotation speeds $v_{\rm rot}$ of $5\%$, $10\%$, and $20\%$ of the critical speed $v_{\rm crit}$. These correspond to surface equatorial speeds of $\sim 25$, $50$, and $100~{\rm km\,s^{-1}}$, respectively, at the zero-age MS stage. We adopt the default MESA implementation of rotation based on \citet{heger2000presupernova}, which includes mixing due to rotationally induced instabilities (see Appendix~\ref{sec:mesa} for details).

The corresponding evolution of surface [C/Fe] and [C/N] with $\log g$ up to the RGB tip is shown in Figure~\ref{fig:CN_norot}d--f. As seen in the figure, the evolution of surface [C/Fe] differs significantly from the non-rotating models. In particular, [C/Fe] begins to decrease much earlier in the RGB phase, at $\log g\sim 1.6$, compared to $\log g\sim 0.9$ in the non-rotating models. Moreover, the total reduction in [C/Fe] by the RGB tip is larger by $\sim 0.2$ dex. The evolution of [C/N] is qualitatively similar, with depletion beginning at $\log g\sim 1.6$ and reaching values lower by $\sim 0.3\hbox{--}0.4$ dex. Together, these effects allow the models with ${\rm [C/Fe]_{ini}}=+0.9$ to reproduce the observed [C/Fe] of 2MASS J01265856+0135153 before reaching the RGB tip. We find that all rotating models with ${\rm [C/Fe]_{ini}}=+0.9$ are consistent with the observed [C/Fe] and [C/N] within the $1\sigma$ uncertainty, although models with higher rotation speeds ($v_{\rm rot}\gtrsim 0.1v_{\rm crit}$) are preferred (see Figure~\ref{fig:CN_norot}d--e). We note that, similar to non-rotating models, the results remain unchanged for models with ${\rm [N/Fe]_{ini}}=0$ (see Section~\ref{sec:Nsolar}).

We note that by the time the stars reach $\log g\sim 1$ in the RGB phase, the surface velocity, even in the fastest rotating model, drops to $\lesssim 2~{\rm km,s^{-1}}$ as the radius increases by nearly two orders of magnitude. Thus, rotation would be practically undetectable in such stars.

Similar to the non-rotating models, the surface [Na/Fe] increase coincides with [C/Fe] and [C/N] depletion at $\log g\lesssim 1.6$, where [Na/Fe] increases by $\sim 0.3$ dex at $\log g\sim 1$ (see Figure~\ref{fig:Na}).  

\section{Kinematic and Orbital Properties of the Stars}
\label{Sect:kinematics}
The chemo-dynamical attributes and possible substructure associations of the two sample stars were examined using their positions in the Toomre diagram and their orbital parameters. The detailed discussion on the analyses are presented in Appendix ~\ref{app:kinematics}. The estimated orbital parameters are listed in Table ~\ref{tab:orbit}.

In the Toomre diagram (Figure~\ref{fig:toomre}) 2MASS J01265856+0135153 exhibits halo-like kinematics. In addition,  based on the estimated value of the perpendicular component of the angular momentum, $L_{\perp}$ listed in Table ~\ref{tab:orbit}, 2MASS J01265856+0135153  fulfills the criteria for membership in the Helmi stream following \citet{Horta2023}. Its large $Z_{\mathrm{max}}$ and considerable orbital inclination provides further support for a Helmi-stream-like orbit. We therefore classify 2MASS J01265856+0135153  as a possible dynamical candidate for the Helmi stream.

The dynamical classification of 2MASS J20031804$-$4317043 is less certain. The star lies in the disc region of the Toomre diagram (Figure~\ref{fig:toomre}), and its strongly bound, low-eccentricity orbit, together with its relatively small radial excursion, provides no compelling evidence for association with any known accreted substructure. Furthermore, it lies on the in-situ side of the empirical boundary defined by \citep{Belokurov2024}, consistent with a possible origin in the early Milky Way. Nevertheless, these kinematic properties do not allow an unambiguous distinction between an inner-halo population and a dynamically heated disc population. We therefore refrain from assigning this star to a specific Galactic substructure or population.

\section{Summary and Conclusions}
\label{Sect:conclusion}
We present a detailed abundance analysis of two newly identified NEMP stars, 2MASS J01265856+0135153 and 2MASS J20031804$-$4317043 based on high-resolution archival spectra obtained with the UVES spectrograph. We derive NLTE stellar parameters and perform NLTE abundance analysis for elements with available model atoms and departure coefficients. Both stars exhibit super-solar ${\rm [N/Fe]}\gtrsim +1.6$ but nearly solar ${\rm [C/Fe]}\lesssim +0.3$ along with low heavy-element enrichment (${\rm [Ba/Fe]}<0$) resembling nitrogen-enhanced counterparts of CEMP-no stars.

The abundance patterns up to the iron-peak in both stars are broadly consistent with Pop III CCSN models involving mixing and fallback, although none provides a perfect fit. In particular, both stars show highly enhanced [Ti/Fe] and super-solar [Mn/Fe], which no model can reproduce simultaneously. The CCSN+sub-$M_{\rm Ch}$ scenario provides the overall best fits for both stars. However, the comparable $\chi^2$ values of the best-fit 2CCSNe models prevent a unique identification of a sub-$M_{\rm Ch}$ SN Ia contribution. For 2MASS J01265856+0135153, the preference for the sub-$M_{\rm Ch}$ SN Ia arises mainly from its better match to the enhanced Ti abundance. For 2MASS J20031804$-$4317043, significant discrepancies remain in several Fe-peak elements, including Ti, Cr, Mn, Co, Ni, and Zn. 
The heavy-element abundances, however, though uncertain, are consistent with the solar system r-process pattern.

The orbital properties of our sample stars underline the diversity of formation environments possible for  CEMP-no stars. Based on the derived values of $L_Z$ and $L_\perp$, 2MASS J01265856+0135153 satisfies the condition for association with the Helmi stream, indicating an origin in a disrupted dwarf galaxy. 2MASS J20031804$-$4317043, on the other hand, has a tightly bound, low-eccentricity orbit consistent with creation in the early Milky Way (heated disc or inner halo) rather than in a later accretion event.

Lastly, we explored whether extensive carbon processing during stellar evolution from an initial CEMP star could produce the observed nitrogen enhancement and low [C/N]. We find that stellar evolution models support this interpretation. The observed [C/Fe] and [C/N] of 2MASS J20031804-4317043 are naturally reproduced by CN processing during RGB evolution in a model with ${\rm [C/Fe]_{ini}}\sim +1.1$ and ${\rm [C/N]_{ini}}=0$ (${\rm [N/Fe]_{ini}}=+1.1$). However, reproducing the corresponding abundances of 2MASS J01265856+0135153 requires the star to be in the AGB phase, which is statistically much less likely due to its shorter duration. An alternative but intriguing possibility is that 2MASS J01265856+0135153 experienced rotational mixing. We find that rotating models with ${\rm [C/Fe]_{ini}}\sim +0.9$ and ${\rm [C/N]_{ini}}=0$ (${\rm [N/Fe]_{ini}}=+0.9$) reproduce the observed [C/Fe] and [C/N] within $1\sigma$ uncertainty, favoring initial rotation velocities of $v_{\rm rot}\gtrsim0.1v_{\rm crit}$. Thus, both stars are consistent with being CEMP-no stars,  i.e., ${\rm [C/Fe]}\geq +0.7$ and ${\rm [Ba/Fe]}\leq 0$ \citep{Aoki2007}.
Importantly, in both cases, the result remains unchanged for models without any nitrogen enhancement, i.e., ${\rm [N/Fe]_{ini}}=0$. Interestingly, rotating models have surface rotation velocities of $\lesssim2~{\rm km\,s^{-1}}$ at $\log g\sim1$, making them observationally difficult to distinguish from non-rotating models. 

In conclusion, within the limitations imposed by our small sample and measurement uncertainties, our analysis supports a picture in which NEMP-like abundance patterns can arise through the evolutionary processing of CEMP stars. Crucially, our results highlight the broader importance of considering rotation in EMP stars and its consequences. We find that rotational mixing can be crucial in evolutionary corrections to observed carbon abundance in the RGB phase. Such effects have been ignored thus far, implying that the current known CEMP-no fraction among EMP stars could be an underestimate. This could have profound implications for our understanding of early carbon enrichment and the nature of the first stars. 

A larger sample of measurements of both carbon and nitrogen abundances in EMP stars will be essential to ascertain the true fraction of CEMP-no stars among EMP stars. Additionally, we need to identify a larger sample of NEMP stars and, in particular, stars with ${\rm [Ba/Fe]}<0$ to confirm whether such stars constitute a distinct population or are evolved CEMP-no stars. This will have important consequences with respect to nitrogen enhancement in the early Universe. 

\begin{acknowledgements}

 DK acknowledges the financial support from the Anusandhan National Research Foundation (ANRF) through the SURE grant with file number (SUR/2022/000748). DK acknowledges ANRF, New Delhi, for the award of a multi-institutional PAIR grant (ANRF/PAIR/2025/000021/ PAIR-A) to the University of Calicut. 

\end{acknowledgements}

\restartappendixnumbering

\appendix 

\section{Elemental Abundances}
\label{app:Elemental Abundances}
\subsection{Details on the Measurement of C, N, O Abundances}
   \label{sec:cno}
     
The spectral synthesis of the CH G-band at $4310\,\text{\AA}$ is carried out to estimate the carbon abundance (middle panel of Figure~\ref{fig:abundances}), yielding a [C/Fe] of $=-0.12$ and $+0.30$ for  2MASS204 J01265856+0135153 and 2MASS J20031804$-$431704, respectively. 
As the observed spectra do not cover the  swan-band near $4737$--$4744\,\text{\AA}$,  the ${}^{12}\mathrm{C}/{}^{13}\mathrm{C}$ ratios could not be measured directly. However, comparison of synthetic spectra with the CH  band near $4315\,\text{\AA}$ enables us to constrain the ratios in both stars. We measured the ${}^{12}\mathrm{C}/{}^{13}\mathrm{C}$ ratios for 2MASS J01265856+0135153 and 2MASS J20031804$-$4317043 to be $5.67$ and $7.33$, respectively. However, these estimates are subject to considerable uncertainty owing to the low sensitivity of the CH G-band to variations in the carbon isotopic ratio.

The spectral synthesis of the CN molecular band near $3883\,\text{\AA}$ was used to determine nitrogen abundances in the sample stars, as presented in the middle panel of Figure~\ref{fig:abundances}. Both stars exhibit strong enhancements in nitrogen, with [N/Fe] $=+1.78$ and $+1.56$, respectively.

The oxygen abundances were determined from the forbidden [O{\sc i}] lines at $6300.30$ and $6363.78~\text{\AA}$. For 2MASS J01265856+0135153, only the [O{\sc i}] $6300.30~\text{\AA}$ line is measurable. However, owing to the poor quality of the observed spectrum in the vicinity of this line, the derived [O/Fe] abundance of $+2.34$ is subject to considerable uncertainty. For 2MASS J20031804$-$4317043, both the [O {\sc i}] $6300.30$ and $6363.78~\text{\AA}$ lines are detected, yielding an [O/Fe] abundance of $+1.47$.

\section{Uncertainties in abundances}
\label{app:Uncertainties}
 Following the procedure described in
\citet{Karinkuzhi2018,Karinkuzhi2021,Riyas2026a}, the uncertainities on the elemental abundances were estimated using the  Eq.~2 of \citet{Johnson2002a},

The quantities,  $\sigma_{T}$, $\sigma_{\log g}$, $\sigma_{\xi}$, and $\sigma_{\mathrm{[Fe/H]}}$  are the typical uncertainties on the atmospheric parameters, which are estimated to be 45~K, 0.18~dex, 0.08~km/s, and  0.10~dex, whereas $\log \epsilon$ represents an elemental abundance. The partial derivatives were derived by varying the atmospheric parameters $T_{\rm eff}$, $\log g$, microturbulence $\xi$, and [Fe/H] by 100~K, 0.5, 0.5~km/s, and 0.5 dex, respectively, for the elements present in 2MASS J01265856+0135153.  For the other elements not detected in 2MASS J01265856+0135153, the derivatives were calculated using the atmospheric parameters of 2MASS J20031804$-$4317043. The observed sensitivity in abundances with respect to the changes in atmospheric parameters is given in Table ~\ref{Tab:uncertainties}. The covariances $\sigma_{T \log g}$ = 7.79, $\sigma_{\log g \xi}$ = $-$0.01 and $\sigma_{\xi T}$ = 2.11 are obtained following the same procedure described in \citep{Johnson2002a, Karinkuzhi2021}. 

We have evaluated $\sigma_{\rm ran}$ as $\sigma_\mathrm{ran} = \sigma_{l}/N^{1/2}$, where $\sigma_{l}$ is the standard deviation of the abundances obtained from the $N$ lines of the considered element and  a random error  $\sigma_{\rm ran} = 0.1$~dex is adopted if only one line is used to determine 
the abundance.  The final error in the abundance ratio is derived using the equation, 
\begin{equation}
\begin{split}
\label{Eq:[X/Fe]}
\sigma^{2}_{\rm [X/Fe]} =\sigma^{2}_{\rm X} + \sigma^{2}_{\rm Fe} - 2\;\sigma_{\rm X,Fe}.
\\
\end{split}
\end{equation}
 Where $\sigma_{\rm X,Fe}$ is the covariance between two abundances (X and Fe) which is derived using equation 6 of \citet{Johnson2002a}.
\begin{table}[t]
\caption{The Abundance Sensitivities ($\Delta \log \epsilon_{X}$) with Variations of the Atmospheric Parameters 
}
\label{Tab:uncertainties}
\begin{tabular}{crrrr}
\hline
\\
       & \multicolumn{4}{c}{$\Delta \log \epsilon_{X}$} \\
        \cline{2-5}\\
 Element&   $\Delta T_{\rm eff}$ & $\Delta \log g$ & $\Delta \xi_t$ &$\Delta$ [Fe/H]   \\
&   ($+$100 K) & ($+$0.5 & ($+$0.5  & ($+$0.5 \\
   &        &  cms$^{-2}$)       &  kms$^{-1}$)& dex) \\
\hline\\

C  & 0.10  &  0.07   &    0.05  &  $-$0.10 \\
N  &  $-$0.20   &  $-$0.30   &  $-$0.02  &   $-$0.16 \\
O  &  $-$0.12  &  $-$0.10    &    $-$0.20  & $-$0.11 \\
Na &  $-$0.18  & $-$0.26 &   $-$0.26  &    $-$0.24 \\
Mg &   $-$0.12  & $-$0.21  &   $-$0.21  &  $-$0.20 \\
Al &   0.10  & $-$0.08  &   $-$0.22  &  $-$0.12 \\
Si &   0.00  & $-$0.10  &   $-$0.05 &  $-$0.14 \\
Ca &  0.04 &  $-$0.05  &     $-$0.06  &   $-$0.05 \\
Sc & 0.02 & 0.13  &     $-$0.05  &    0.02 \\
Ti &  0.00  &  0.14   &    $-$0.05  &   $-$0.10 \\
V &  0.02  & $-$0.13   &    $-$0.15  &   $-$0.08 \\
Cr &  0.11 &  0.01   &    $-$0.04  &  $-$0.15 \\
Mn &  0.16  & $-$0.08   &    $-$0.27  &    0.03 \\
Fe &  0.21  & $-$0.07   &  0.05   &  0.09   \\
Co &   0.13  &  0.02  &    $-$0.05  &    0.00 \\
Ni &  0.03  & $-$0.01  &    $-$0.02  & $-$0.05 \\
Cu &  0.10   &  $-$0.06   &  $-$0.03    &  $-$0.23   \\
Zn &  0.02  &  0.09   &     0.02  &   $-$0.02 \\
Sr &  $-$0.13  & $-$0.01   &    $-$0.20 &   $-$0.01  \\
Y  &  0.02  &  0.14   &     0.00  & $-$0.01 \\
Zr &  0.04  &  0.10  &    0.02  &  $-$0.07\\
Mo &  0.04  & $-$0.03   & $-$0.08    & $-$0.26   \\
Ba &  0.02  &  0.17   &     0.02  &    0.03 \\
La &  0.01  &  0.02   &    0.02  &   0.05 \\
Ce &  0.01  &  0.03  &   $-$0.02  &  $-$0.02\\
Pr &  0.01  &  0.13   &   0.03  &   0.01 \\
Nd &  0.05  &  0.07   &   $-$0.01  &   0.05  \\
Sm & 0.09  &  0.06   & $-$0.02  & $-$0.18   \\
Eu & 0.06  &  0.10   &  0.04  &   0.08 \\
Dy &  0.06  &  0.11  &     0.07  &   0.04 \\
Ho &  0.04  & 0.18  &    0.03  &   0.01 \\
Er & $-$0.03  & 0.09  &    0.01  &   0.02 \\
Yb & 0.10 &  0.21   &    $-$0.20  &   0.05 \\
\hline
\end{tabular}
\tablecomments{The changes in abundances ($\Delta \log \epsilon_{X}$) with variations of the atmospheric parameters in 2MASS J01265856+0135153. As Cu, Mo, and Sm lines are not detectable in 2MASS J01265856+0135153; abundance sensitivities for these elements were derived in 2MASS J20031804$-$4317043, which has almost identical stellar parameters.}
\end{table}

\section{MESA Model Parameters}
\label{sec:mesa}

The parameters associated with various aspects of stellar evolution are primarily adopted from \citet{MIST1}. These parameters are calibrated to match the solar values. We adopt solar-scaled abundances with \citet{Asplund2009} as the reference solar abundance.
With regard to convective mixing, we adopt the mixing length theory (MLT) implementation of \citet{henyey1965} with mixing length parameter $\alpha_{\rm MLT}=1.82$. We adopt the Ledoux criteria for the convective boundary and use the exponential overshoot scheme to model the overshoot mixing. The values of the overshoot parameters are taken to $f_{\rm ov}=0.016$ and $0.0174$ for the core and the envelope, respectively. Semiconvection is modelled as a diffusive process following \citet{langer1983} with the value for the corresponding free parameter $\alpha_{\rm sc}=0.1$. Thermohaline mixing, which is particularly important for mixing during the RGB phase, is also modelled as a diffusive process following \citet{kippenhahn1980} with the value for the corresponding free parameter $\alpha_{\rm th}=1000$, similar to \citep{charbonnel2007}. This value of $\alpha_{\rm th}$ results in good agreement with observed abundance anomalies in many RGB stars. 

We use a reaction network of 53 isotopes based on the 49-isotope network \texttt{mesa\_49.net} with four additional isotopes, $^{40}$Ca, $^{48}$Ti, $^{56}$Fe, and $^{64}$Zn. The \texttt{mesa\_49.net} network can follow the detailed nucleosynthesis associated with H, He, and C/O burning. We adopt the Reimers mass loss formula with $\eta_{\rm R}=0.1$ for the RGB phase and the Blocker mass loss prescription with $\eta_{\rm R}=0.2$ for the AGB phase \citep{Reimers1975,Bloecker1995}. We use the \citet{ferguson2005} opacities for low temperatures along with OPAL Type I, which changes to OPAL Type II post-H burning. 

We use the default setup for rotation in MESA. These include mixing due to dynamical shear instability, secular shear instability, Solberg–Hoiland instability, Eddington–Sweet circulation, and Goldreich–Schubert–Fricke instability. The rotational mixing is modelled as a diffusive process where the mixing efficiency is controlled by free parameters $f_{c}$ and $f_\mu$. The former is an overall multiplicative factor to the total diffusion coefficient due to rotation, and the latter controls the sensitivity of rotational mixing to the composition gradient. We use the default value of $f_{c}=1/30$ and $f_\mu=0.05$ similar to \citet{heger2000presupernova}.
\section{Theoretical scenarios}
\label{app:theoretical scenarios}

We compare the observed abundances with theoretical abundance patterns predicted by six different enrichment scenarios:
\begin{enumerate}
\item CCSN: Ejecta from a single Pop III CCSN that undergoes mixing and fallback. 
\item 2CCSNe: A combination of ejecta from two Pop III CCSNe, one of which undergoes mixing and fallback.
\item CCSN+QCH: A combination of ejecta from a Pop III CCSN that undergoes mixing and fallback and the wind ejecta from a rapidly rotating quasi-chemically homogeneous (QCH) star. 
\item CCSN+PISN: A combination of ejecta from a single Pop III CCSN that undergoes mixing and fallback and a single Pop III PISN. 
\item CCSN+near-${\rm M_{Ch}}$: A combination of ejecta from a Pop III CCSN that undergoes mixing and fallback and a near-Chandrasekhar-mass (near-${\rm M_{Ch}}$) SN Ia. 
\item CCSN+sub-${\rm M_{Ch}}$: A combination of ejecta from a Pop III CCSN that undergoes mixing and fallback and a sub-Chandrasekhar-mass (sub-${\rm M_{Ch}}$) SN Ia. 

\end{enumerate}
\begin{table*}
\centering
{\scriptsize\tabcolsep=12.0pt  
\caption{Best-fit Models and Corresponding Parameters along with the Dilution Mass from Six Scenarios Compared to the Observed Data. }
\label{tab:best_fit_parms}
\begin{tabular}{|c|c|c|c|c|c|c|c|c|}
\hline
    Star&Scenario&Model name&$E_{\rm exp}$ &$\chi^2$&$\alpha$&$\Delta M_{
    \rm cut}$&$\Delta M_{\rm fb}$&$M{\rm_{dil}}$\\
    && & ($\times 10^{51}\,\erg$)& &&(\Msun) &(\Msun)& ($\times 10^4\,{\rm M}_{\odot}$)\\
          \hline
    \multirow{8}{*}{\rotatebox[origin=c]{90}{ 2MASS J01265856+0135153}}&CCSN&\texttt{z15.2}-$S_4$&1.2 &6.05 &-- &0.85 &0.67 & 1.04 \\
    \cline{2-9}
        
         &\multirow{2}{*}{2CCSNe}  &\texttt{z10.6}-$S_4 +$&1.2 & \multirow{2}{*}{4.59}& \multirow{2}{*}{0.58} &0.05 &0.00 & 1.99 \\ 
         &                         &\texttt{z18.8}-$S_4$  &1.2 &                      &                       &1.82 &1.69 & 1.44 \\ 
         \cline{2-9}
         &CCSN+                    &\texttt{z11.2}-$S_4 $+&1.2 & \multirow{2}{*}{5.34}& \multirow{2}{*}{0.20} &0.17 &0.13 & 1.03 \\
         &QCH                      &\texttt{z30}          &   -- &                     &                       & --  & --    &4.13 \\
         \cline{2-9}
         &  CCSN+                  &\texttt{z15.2}-$S_4$  &1.2 & \multirow{2}{*}{5.70}& \multirow{2}{*}{0.002}&0.85  & 0.69& 1.00 \\
         &near-${\rm M_{Ch}}$                 &N100\_Z0.01           & -- &                      &                     &--   &--   &$5.01\times10^2$ \\ 
         \cline{2-9}
         &CCSN+                    &\texttt{z17}-$S_4$    & 1.2& \multirow{2}{*}{3.62}& \multirow{2}{*}{0.02} &  1.41& 1.04& 1.20 \\
         &sub-${\rm M_{Ch}}$& M08\_05         & --                   &    &                      &--                     &--   &$5.89\times10^3$\\ 
         \cline{2-9}
         &CCSN+                    &\texttt{z15.2}-$S_4$    & 1.2& \multirow{2}{*}{5.90}&\multirow{2}{*}{0.0002} &0.85  & 0.68& 1.00 \\
         &PISN                     &80 ${\rm M}_{\odot}$ He core         & 17.8 &                      &                    &  --   &    -- &$5.00\times10^3$\\
        \hline
     \multirow{8}{*}{\rotatebox[origin=c]{90}{ 2MASS J20031804-4317043}}&CCSN&\texttt{z16.8}-$S_4$&1.2 &10.68 &-- &1.50 &1.07 & 1.02 \\
    \cline{2-9}
        
         &\multirow{2}{*}{2CCSNe}  &\texttt{z11.1}-$S_4 +$&1.2 & \multirow{2}{*}{9.54}& \multirow{2}{*}{0.43} & 0.04  &0.00 & 1.77 \\ 
         &                         &\texttt{z26.5}-$S_4$    &1.2 &                      &                       &  4.18 &4.09 & 2.34 \\ 
         \cline{2-9}
         &CCSN+                    &\texttt{z11}-$S_4 $+  &1.2 & \multirow{2}{*}{10.43}& \multirow{2}{*}{0.33}& 0.10  &0.05 & 1.00 \\
         &QCH                      &\texttt{z35}          &  --  &                      &                       & --  &  --   & 2.04 \\
         \cline{2-9}
         &  CCSN+                  &\texttt{z16.8}-$S_4$    &1.2 &\multirow{2}{*}{10.68}& \multirow{2}{*}{0.0005}&  1.5 &1.08 & 1.00 \\
         &near-${\rm M_{Ch}}$                 &N100\_Z0.01           & -- &                      &                     &--   &--   &$1.90\times10^3$ \\ 
         \cline{2-9}
         &CCSN+                    &\texttt{z20}-$S_4$  & 1.2& \multirow{2}{*}{9.08}& \multirow{2}{*}{0.03} & 2.67  & 2.32& 1.18 \\
         &sub-${\rm M_{Ch}}$& M09\_10         & --                   &    &                      &--                     &--   &$3.80\times10^1$\\ 
         \cline{2-9}
         &CCSN+                    &\texttt{z16.8}-$S_4$  & 1.2&\multirow{2}{*}{10.63}&\multirow{2}{*}{0.0008}&  1.50 & 1.08& 1.02 \\
         &PISN                     &65 ${\rm M}_{\odot}$ He core          &  4.9  &                      &                       &  --   &   --  &$1.28\times10^3$\\
        \hline
         
\end{tabular}
}
\end{table*} 

The PISN yields are adapted from \citet{heger2002}, which include models of Pop III stars with He core masses of $65\hbox{--}130\,{\rm M}_{\odot}$ corresponding to an initial progenitor mass of $\sim 140\hbox{--}260\,{\rm M}_{\odot}$. 
The wind ejecta from QCH stars are adapted from ~\citet{jeenaCEMP2023}.
The CCSN yields are adapted from the Pop III models ranging from $10\hbox{--}30\,{\rm M}_{\odot}$ presented in \citet{jeena2024ApJ}. These models are computed using the 1D hydrodynamic stellar evolution code \textsc{kepler} \citep{weaver1978,rauscher+2003}. A co-processing adaptive reaction network is used to calculate multizone nucleosynthesis throughout the evolution of a star, from birth to death, with reaction rates as described in~\citet{rauscher2002nucleosynthesis}.

For each CCSN progenitor, we consider two choices of the initial mass cut, $M_{\rm cut,ini}$, below which the material is assumed to fall back onto the proto-neutron star. These are referred to as the $Y_{\rm e}$ and $S_4$ models. In the $Y_{\rm e}$ models, $M_{\rm cut,ini}$ is chosen at the edge of the Fe core where there is a jump in $Y_{\rm e}$ whereas in $S_4$ models, it is chosen to be at the location where the entropy per baryon exceeds $4k_{\rm B}$. The CCSN models are labelled with the progenitor mass and the choice of $M_{\rm cut,ini}$. For example, a $Y_{\rm e}$ CCSN model from a $15\,{\rm M}_{\odot}$ Pop III star is labelled as \texttt{z15}-$Y_{\rm e}$.   

For all CCSN progenitors, we consider explosion energies of $E_{\rm exp}=1.2\times10^{51}\,\erg$ and $1.2\times10^{52}\,\erg$. Mixing and fallback in the CCSN models are parametrized by the final mass cut, $M_{\rm cut,fin}$, and the ejected fraction, $f_{\rm cut}$. Material above $M_{\rm cut,fin}$ is assumed to be completely ejected, while a fraction $f_{\rm cut}$ of the material between $M_{\rm cut,ini}$ and $M_{\rm cut,fin}$ is ejected. Thus, the mass that falls back onto the central remnant following the explosion is
\begin{equation}
\Delta M_{\rm fb}=(1-f_{\rm cut})\Delta M_{\rm cut},
\end{equation}
where
\begin{equation}
\Delta M_{\rm cut}=M_{\rm cut,fin}-M_{\rm cut,ini}.
\end{equation}

The near-${\rm M_{Ch}}$ SN1a yields are adopted from the delayed detonation model N100\_Z0.01 by \citet{2013seitenzahl}, which corresponds to the explosion of a white dwarf with initial metallicity of $0.01\,{\rm Z_\odot}$ and a central density of $2.9\times10^{9}{\rm \,g\,cm^{-3}}$. The sub-${\rm M_{Ch}}$  SN1a yields are adapted from the eleven double detonation models presented in \citet{2021gronow}, which have an initial metallicity of $0.001\,{\rm Z_\odot}$ of white dwarfs with CO core masses of $0.8$--$1.1\,{\rm M}_{\odot}$ and He shell masses of $0.02$--$0.1\,{\rm M}_{\odot}$. The models are labelled according to the CO-core and He-shell masses. For example, M08\_05 refers to a CO core mass of $0.8\,{\rm M}_{\odot}$ and He shell mass of $0.05\,{\rm M}_{\odot}$.

For the 2CCSNe, CCSN+QCH, CCSN+PISN, and CCSN+SN Ia scenarios, the relative contribution of the two enrichment sources is parameterized by a single mixing parameter, $\alpha$, given by
\begin{equation}
\alpha = \frac{M_{\rm dil,CCSN}}
{M_{\rm dil,CCSN}+M_{\rm dil,S2}},
\label{eq:alpha}
\end{equation}
where $M_{\rm dil,CCSN}$ and $M_{\rm dil,S2}$ are the effective dilution masses associated with the CCSN and the second enrichment source, S2, respectively.

To be consistent with the effective dilution masses inferred from detailed simulations of inhomogeneous metal mixing in the early Galaxy~\citep{chiaki2018,magg2020minimum}, we impose a minimum dilution mass of $10^4\,{\rm M}_{\odot}$ for SN Ia models and for CCSN models with explosion energies $\leq 1.2\times10^{51}\,\erg$. For high-energy CCSN and PISN models, we adopt a minimum dilution mass of $10^5\,{\rm M}_{\odot}$.

The best-fit model for each enrichment scenario is determined by minimizing $\chi^2$ by following the procedure described in \citet{heger2010nucleosynthesis,jeenaCEMP2023,jeena2024ApJ}. For a given fit involving two enrichment sources, S1 and S2, the relative contribution of each source to an element ${\rm X}_i$ can be quantified by the fraction $\eta_{\rm S1}({\rm X}_i)$ and $\eta_{\rm S2}({\rm X}_i)$ of the total elemental yield, $Y_{{\rm X}_i}$, such that
\begin{equation}
\eta_{\rm S1}({\rm X}_i)+\eta_{\rm S2}({\rm X}_i)=1.
\end{equation}

We note that Sc is treated as an upper limit in all scenarios involving CCSN ejecta. This is because Sc is dominantly produced in neutrino-processed, proton-rich ejecta that are not included in our 1D calculations \citep{siverding2020ApJ,wang2024ApJ}.

\begin{figure}
    \centering
    \includegraphics[width=\columnwidth]{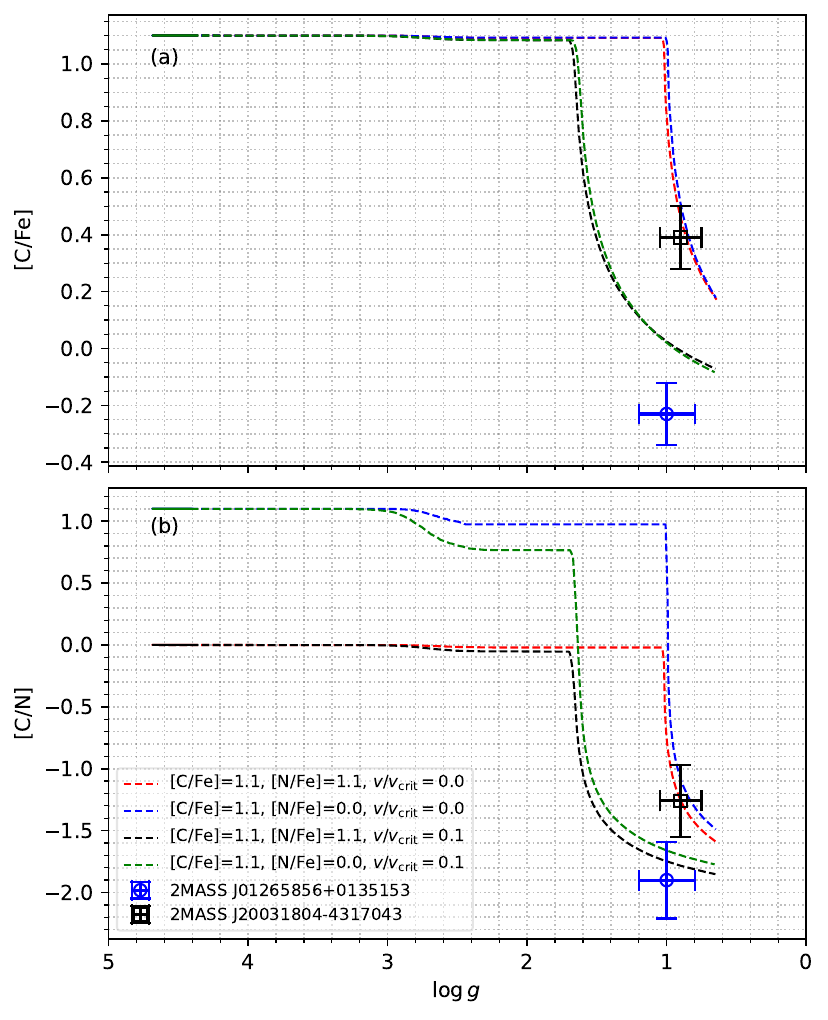}
    \caption{(a) Evolution of surface [C/Fe] with $\log g$ for a $0.8\,M_\odot$ model with ${\rm [Fe/H]}=-3.3$ with ${\rm [C/Fe]_{ini}}=+1.1$. The non-rotating model and a rotating model with $v_{\rm rot}$ of $5\%$ of critical speed with default nitrogen abundance of ${\rm [N/Fe]_{ini}}=+1.1$ (${\rm [C/N]_{ini}}=0$) are compared with corresponding models with ${\rm [N/Fe]_{ini}}=0$. (b) Corresponding [C/N] evolution with $\log g$. The evolution is only shown up to the RGB tip.}
    \label{fig:Nsolar}
\end{figure}
\section{Evolution of surface abundance with [N/Fe]=0}
\label{sec:Nsolar}
To illustrate that the results are almost independent of the initial nitrogen enhancement as long as carbon abundance is much larger than nitrogen, we compare the evolution of the models with ${\rm [C/Fe]_{ini}}=+1.1$ with two different initial nitrogen abundances. We consider an initial enhancement of nitrogen ${\rm [N/Fe]_{ini}}=0$ corresponding to ${\rm [C/N]_{ini}}=+1.1$  and compare it with the model with the default value of ${\rm [N/Fe]_{ini}}=+1.1$ corresponding to ${\rm [C/N]_{ini}}=0$. Figure~\ref{fig:Nsolar} shows the corresponding evolution for both non-rotating models and a model with $v/v_{\rm crit}=0.1$. As seen in the figure, the evolution of [C/Fe] with $\log g$ is almost indistinguishable between models with ${\rm [N/Fe]_{ini}}=0$ and ${\rm [N/Fe]_{ini}}=+1.1$. The evolution of [C/N] with $\log g$ shows that even though the model with ${\rm [N/Fe]_{ini}}=0$ starts out with a much higher [C/N] initially, it eventually matches the default model curves ${\rm [N/Fe]_{ini}}=+1.1$ when carbon starts to decrease sharply below $\log g~1$ (for non-rotating) and $\sim 1.6$ (for rotating) and are almost identical beyond that. Because initial nitrogen is lower in ${\rm [N/Fe]_{ini}}=0$, the [C/N] values are slightly higher by $\lesssim 0.1$ dex compared to models with ${\rm [N/Fe]_{ini}}=+1.1$.

\begin{figure}
    \centering
    \includegraphics[width=\columnwidth]{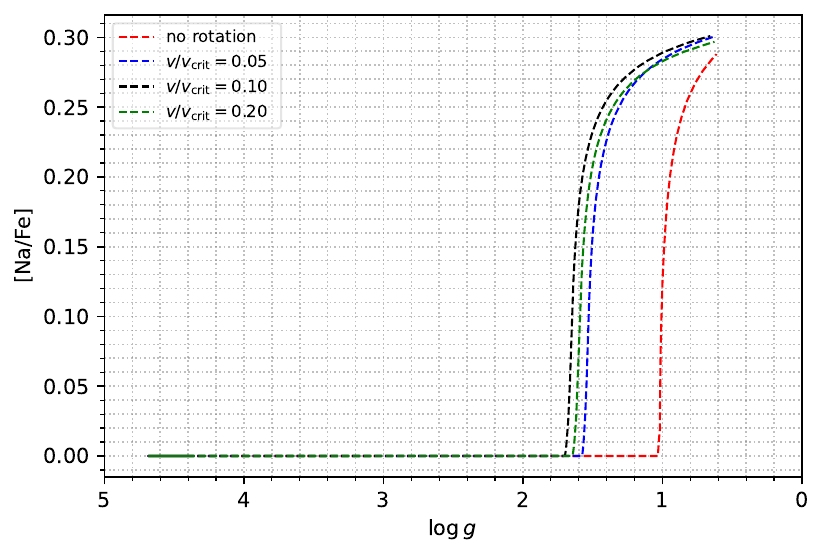}
    \caption{Evolution of surface [Na/Fe] with $\log g$ for a $0.8\,M_\odot$ model with ${\rm [Fe/H]}=-3.3$ with ${\rm [C/Fe]_{ini}}=+1.1$. Models with no rotation and rotating models with $v_{\rm rot}$ of $5\%$, $10\%$, and $20\%$ of the critical speed $v_{\rm crit}$ are plotted. The evolution is only shown up to the RGB tip.}
    \label{fig:Na}
\end{figure}
\section{Evolution of Surface Sodium Abundance}
\label{sec:Na}
The evolution of surface [Na/Fe] with $\log g$ is shown in Figure~\ref{fig:Na} for models with ${\rm [C/Fe]_{ini}}=+1.1$. The corresponding evolution for models with ${\rm [C/Fe]_{ini}}=+0.9$ are identical. For the non-rotating model, [Na/Fe] starts to increase at $\log g \sim1$, while for rotating models it starts to increase earlier at $\log g\sim 1.6$. The overall increase in [Na/Fe] is $\sim 0.3$ dex for all models up to the RGB tip.
\section{Toomre Diagram and orbital properties}
\label{app:kinematics}

 Using Gaia DR3 astrometric data \citep{GaiaCollaboration2023} and distances from \citet{Bailer-Jones2021}, we examined the kinematics of the sample stars using  the axisymmetric Milky Way potential of \citet{McMillan2017}, implemented as  McMillan17 with the \textsc{galpy} package \citep{Bovy2015}.  For the analysis, the orbits were integrated backward in time for 10 Gyr with a time step of 2 Myr. The observed positions, distances, proper motions, and heliocentric radial velocities were converted into the Galactocentric reference frame by considering that the Solar Galactocentric distance $R_{\odot}$
 = 8.34 kpc \citep{Reid2014}, Local Standard of Rest circular speed $V_{\mathrm{LSR}}$=-233.1 km/s \citep {McMillan2017}, solar height above the plane $z_\odot = 25\,\mathrm{pc}$, and solar motion with respect to the LSR ($U_{\odot}$, $V_{\odot}$, $W_{\odot}$) = (11.1, 12.24, 7.25)~km/s \citep{Schonrich2010}.
To determine uncertainties on the orbital parameters, we carried out 1000 Monte Carlo realizations for each star, randomly sampling the distance, the proper motions, and radial velocities from their respective error distributions. The obtained orbital parameters, along with their uncertainties, are presented in Table \ref{tab:orbit}.

\begin{figure}
    \centering
 \includegraphics[width=0.9\columnwidth]{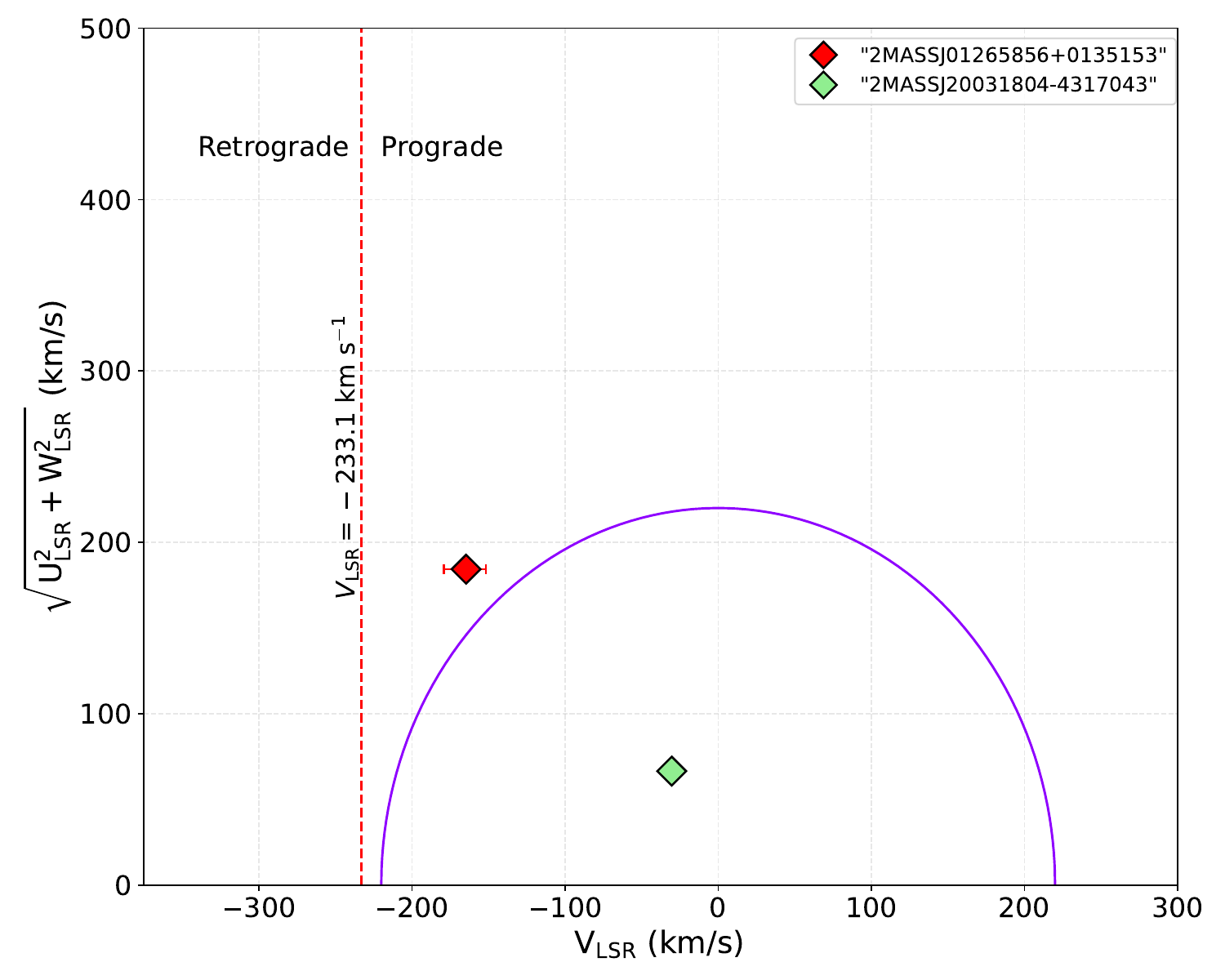}   
    \caption{ {Toomre diagram displaying the kinematic properties of the program stars in the $\sqrt{U_{LSR}^{2} + W_{LSR}^{2}}$ - \(V_{LSR}\) plane. The solid purple curve represents the boundary corresponding to a total space velocity of \(220~\text{km\,s}^{-1}\), and the vertical dashed red line shows \( V_{LSR} = -233.1~\mathrm{km\,s^{-1}}\), distinguishing prograde and retrograde orbits \citep{McMillan2017}.}}
    \label{fig:toomre}
\end{figure}

 In the Toomre diagram (Figure~\ref{fig:toomre}), both the stars have $V_{\rm LSR}$ values demonstrating prograde motion relative to the Local Standard of Rest. The star 2MASS J01265856+0135153 shows the kinematics of a dynamically hot population and exhibits halo-like kinematics, whereas 2MASS J20031804$-$4317043 is located in the thick disc region of the Toomre diagram \citep{Bensby2014}. However, the orbital properties of 2MASS J20031804$-$4317043 show that its present-day velocity alone does not completely determine the extent of its Galactic orbit.
It is evident from the values presented in Table \ref{tab:orbit} that neither star satisfies the thick-disk requirement, as prograde orbits with $|Z_{\max}| \leq 3$ kpc and $e<0.75$ are indicative of the thick disc \citep{Cordoni2021, Hong2024, Xu2025}. 2MASS J01265856+0135153  shows a vertically extended and moderately eccentric halo orbit, while
2MASS J20031804$-$4317043 has a substantially lower eccentricity compared to 2MASS J01265856+0135153 , and its more confined radial excursion demonstrates a more tightly bound and less eccentric orbit than that of 2MASS J01265856+0135153.

The orbital parameters, presented in Table \ref{tab:orbit} provide additional restrictions on the dynamical characteristics \citep{Naidu2020,Horta2023} of the programme stars. The prograde motion of both stars is indicated by positive $L_z$  in the adopted Galactocentric coordinate system. The less negative energy of 2MASS J01265856+0135153  shows that it is more loosely bound than 2MASS J20031804$-$4317043, while its significantly larger $L_z$ indicates a stronger prograde angular-momentum component. In addition, according to the empirical $E - L_z$ boundary suggested by \citep{Belokurov2024}, 2MASS J01265856+0135153 lies on the accreted side of the boundary, while 2MASS J20031804$-$4317043 occupies the in-situ side.

\begin{table}[H]
\centering
\setlength{\tabcolsep}{2pt}
\caption{Orbital Parameters of the Programe Stars.}
\label{tab:orbit}
\begin{tabular}{lcc}
\hline\hline
& 2MASS &2MASS \\
Parameter &
J01265856 +0135153 &
J20031804$-$4317043\\
\hline

$Z_{\max}$ (kpc) &
$14.30^{+1.05}_{-1.06 }$ &
$6.23^{+0.33}_{-0.51}$ \\

$r_{\rm peri}$ (kpc) &
$5.57^{++0.39}_{-0.48}$ &
$3.62^{+0.48}_{-0.23}$ \\

$r_{\rm apo}$ (kpc) &
$17.48^{+1.02}_{-0.90}$ &
$6.31^{+0.25}_{-0.19}$ \\

$e$ &
$0.52^{+0.39}_{-0.48}$ &
$0.27^{+0.02}_{-0.04}$ \\

$L_x$(kpc~km~s$^{-1}$) &$912.22^{+19.91}_{-45.31}$ &
$963.49^{+81.74}_{-83.02}$ \\

$L_y$ (kpc~km~s$^{-1}$) &
$-1379.10^{+66.47}_{-53.09}$ &
$244.52^{+21.70}_{-17.70}$ \\

$L_z$ (kpc~km~s$^{-1}$) &
$1080.89^{+80.90}_{-103.39}$ &
$140.32^{+160.40}_{-162.91}$ \\

$L_\perp$ (kpc~km~s$^{-1}$) &
$1646.94^{+48.97}_{-56.80}$ &
$993.97^{+79.84}_{-79.62}$ \\

$E$ (km$^2$~s$^{-2}$) &
$-136388.98^{+1594.08}_{-1477.62}$ &
$-177809.91^{+3060.85}_{-2223.17}$ \\

\hline

\end{tabular}
\end{table}

\bibliography{CEMP-ref}
\bibliographystyle{aasjournalv7}

\end{document}